\documentclass[aps,pra,onecolumn,11pt,tightenlines,notitlepage,superscriptaddress,longbibliography,nofootinbib,floatfix]{revtex4-2}

\usepackage{graphicx}
\usepackage{amsmath,amssymb}
\usepackage{xcolor}
\usepackage[colorlinks=true,allcolors=blue]{hyperref}

\begin{document}

\title{Self-evolving AI agents acquire and transfer experimental know-how}

\author{Kailu Zhou}
\altaffiliation{These authors contributed equally to this work.}
\author{Abdur-Raheem Al-Hallak}
\altaffiliation{These authors contributed equally to this work.}
\author{Logan Sundaram}
\author{Ruhi Yusuf}
\author{Jianyao Gu}
\author{James Hu}
\author{Shawn Chen}
\author{Yulong Dong}
\email{dongyl@umich.edu}
\author{Zheshen Zhang}
\email{zszh@umich.edu}
\affiliation{Department of Electrical Engineering and Computer Science, University of Michigan, Ann Arbor, Michigan 48109, USA}

\date{December 30, 2026}

\begin{abstract}
Scientific discovery hinges on scientific knowledge and on experimental know-how, the practical judgment that makes apparatus deliver a result. Know-how is largely tacit and travels with people, so it accumulates slowly and spreads poorly. Artificial-intelligence agents now run experiments and retain guidance or experience across sessions, but it has yet to be shown that know-how acquired through their own physical investigations can be transferred to other agents to advance experimental research. Here we demonstrate eSPIRIT, a framework in which agents acquire, refine, and share both forms of expertise through a closed loop of modeling, experimentation, and self-evolution. Collaborating agents consolidate their know-how (lessons, tool coordination, and workflows) and data into a shared memory, which improved their performance on two physical platforms. On a quantum optical receiver, agents that restructured the decision logic matched the best machine-learned design with one-third of the hardware resources. Agents that inherited memory from a six-state task learned faster on an eight-state task, reaching the same error in less than half the time taken by agents without it. Measured on the hardware, a receiver designed with the learned workflow had an error 29\% below that of the best conventional design and is, to our knowledge, the first experimental eight-state quadrature-amplitude receiver to surpass the standard quantum limit. On a coupled-ring photonic chip, agents starting from one human demonstration steered a Kerr comb through Turing-roll states to a soliton. With this memory, extended by a few runs on a second chip, agents also reached a soliton there, whereas agents without memory did not within an hour. These results establish that agents can make experimental know-how cumulative and transferable, a capability that has so far rested with human researchers.
\end{abstract}

\maketitle

\section{Introduction}\label{sec:introduction}

Experimental science is driven by two kinds of expertise. Scientific knowledge---theories, models, and measured relationships---describes physical systems. Know-how---recognizing artifacts, diagnosing failures, and finding the right recipe for combining tools and ordering steps---is the practical judgment that turns this knowledge into working experiments. Much of this know-how is acquired through experience and remains only partly captured in publications and protocols~\cite{Collins1974}: a record sapphire Q factor, for instance, was reproduced by other groups only after researchers visited the original laboratory~\cite{Collins2001}. Because know-how moves with people rather than with papers, laboratories repeatedly solve problems that have already been solved elsewhere.

Artificial-intelligence (AI) agents could break this pattern, because what an agent learns can be documented and passed to another. AI systems already act on physical experiments. Self-driving laboratories couple models with automated execution in chemistry and materials science~\cite{Burger2020,Szymanski2023}, and agents built on large language models (LLMs) plan experiments, coordinate tools, propose hypotheses, and build models from data~\cite{Boiko2023,Bran2024,Gottweis2026,Kleidermacher2026}. Some agents also retain what they learn. For example, in software environments, agents accumulate reflections, skills, and reusable workflows~\cite{Shinn2023,Wang2024Voyager,Wang2025AWM,Zhang2025AFlow}, and in computational materials research, distilled memory transfers across tasks and models~\cite{Liu2026Memory}, and skills that one model has verified raise the success of another on materials-science and chemistry benchmarks~\cite{huang2026cumulative}. Laboratory agents store operating knowledge that experimentalists supply~\cite{Cao2025,Vriza2026} or record in notebooks~\cite{Liu2026Notes2Skills}, and a multi-agent system on an optical platform consolidates completed studies into reusable experience but does not test whether that experience improves later work~\cite{Yang2026}. Robotic wet-lab agents have begun to reuse experience from their own trials in routine tasks such as solution preparation~\cite{Wang2026LabEvolver,Xu2026LabApprentice}. None of these systems yet turns an agent's own physical trials into know-how that other agents inherit and use to do better on a research-grade problem. Without that step, each new agent, like each new laboratory or experimentalist, must relearn what its predecessors already worked out.

Here we take that step: agents acquire experimental know-how from their own trials and pass it to other agents, and the inherited know-how yields measured gains in experimental performance. In our framework, eSPIRIT (evolving Scientific Practice through Iterative Refinement and Interagent Transfer), researchers supply objectives, simulation and instrument tools, and operating constraints, along with demonstrations. A theorist agent designs and simulates candidate realizations, an experimentalist agent tests them on hardware, and a supervisor agent coordinates the two. After each run, the supervisor distills what was learned into a shared memory, which agents on a new task or device inherit. The memory holds know-how at three levels (research workflows, tool coordination, and lessons), together with data. We call this process self-evolution: the agents' memory evolves with experience, without retraining the underlying language model.

We apply eSPIRIT to two platforms that call for different kinds of know-how. The first is an adaptive quantum receiver~\cite{Dolinar1973,Bondurant1993,Cook2007,Burenkov2021} [Fig.~\ref{fig:agentic_receiver}(a)] that discriminates nonorthogonal coherent states with a photon-counting decision tree executed in real time~\cite{Becerra2013,Cui2022}. Here know-how is a design strategy that determines when to restructure a decision tree, reoptimize its settings, and test a candidate realization on hardware, whose imperfections make the simulated optimum an unreliable guide~\cite{Zhou2026QRTL}. We gave the agents tools but no memory and let them build up know-how over successive runs on a six-state quadrature-amplitude-modulation (6QAM) receiver. With this know-how, they restructured its decision logic and matched the error of the best previously reported 6QAM receiver, designed by machine learning~\cite{Cui2022}, with only one-third of its decision-tree nodes. Agents that inherited memory from this task then learned faster on the eight-state QAM (8QAM) task than agents without it, in three runs of each. Implemented on the receiver hardware, the agents' best design reached an error 29\% below that of the best conventional design~\cite{Becerra2013} and 40\% below the standard quantum limit (SQL), with detector inefficiency counted against the receiver. Receivers have beaten this limit for eight phase- or frequency-shift-keyed states~\cite{Jabir2020,Burenkov2020,Jabir2023}; to our knowledge, this is the first 8QAM experiment to do so.

The second is an integrated nonlinear photonic platform [Fig.~\ref{fig:agentic_solitons}(a)], a silicon nitride photonic molecule of two coupled microrings that generates Kerr microcombs. Its dissipative Kerr solitons turn a continuous-wave laser into a low-noise frequency comb on a chip~\cite{Herr2014, RevDissipativeKerrSolitonsInOpticalMicroresonators} for optical timekeeping~\cite{Weiner25VernierMicrocombs}, high-speed communication~\cite{Aflatouni25MultiWavelengthSource}, and precision spectroscopy~\cite{Vahala16SolitonDualComb, Vahala21MidInfraredDualComb}, but they are hard to reach. In a single ring, the soliton exists only in a narrow range of detuning on the thermally unstable, red-detuned side of the resonance, which limits the comb bandwidth~\cite{Coen13UniversalKerrCombScaling} and calls for dedicated access techniques~\cite{Kippenberg17SolitonSwitching, KippenbergPowerKick16, LipsonThermalTuning16, Bowers20TurnkeySolitonMicrocombs}. A second, coupled ring can move the soliton to the thermally stable, blue-detuned side and raise the conversion efficiency~\cite{SurpNLOConvEffSoliton23}, but it adds parameters to control and enlarges the number of possible comb states~\cite{Lipson15TunableCombCoupled, Weiner15NormalDispersionMicrocombs, Kippenberg21PhotonicDimer}. Here know-how is an operating procedure that determines which parameter to change, in what order and by how much, and how to recover a lost comb. A model predicts the settings at which the known states exist, from Turing patterns~\cite{Huang2017} to solitons in photonic molecules~\cite{Helgason2021}, but not how to reach them through a hysteretic landscape~\cite{Herr2014}. We gave the agents one human demonstration of a soliton and let them build up know-how over successive runs. They explored comb states across ring splitting, pump detuning, and pump power, stepping through Turing rolls and into the soliton. With the resulting memory, all runs reached a soliton within about six minutes; without it, none of them did in 30 minutes. Once this memory was transferred to a second chip with different coupling, agents also reached a soliton there, whereas agents without memory did not.

\begin{figure}[t]
    \centering
    \includegraphics[width=1\linewidth]{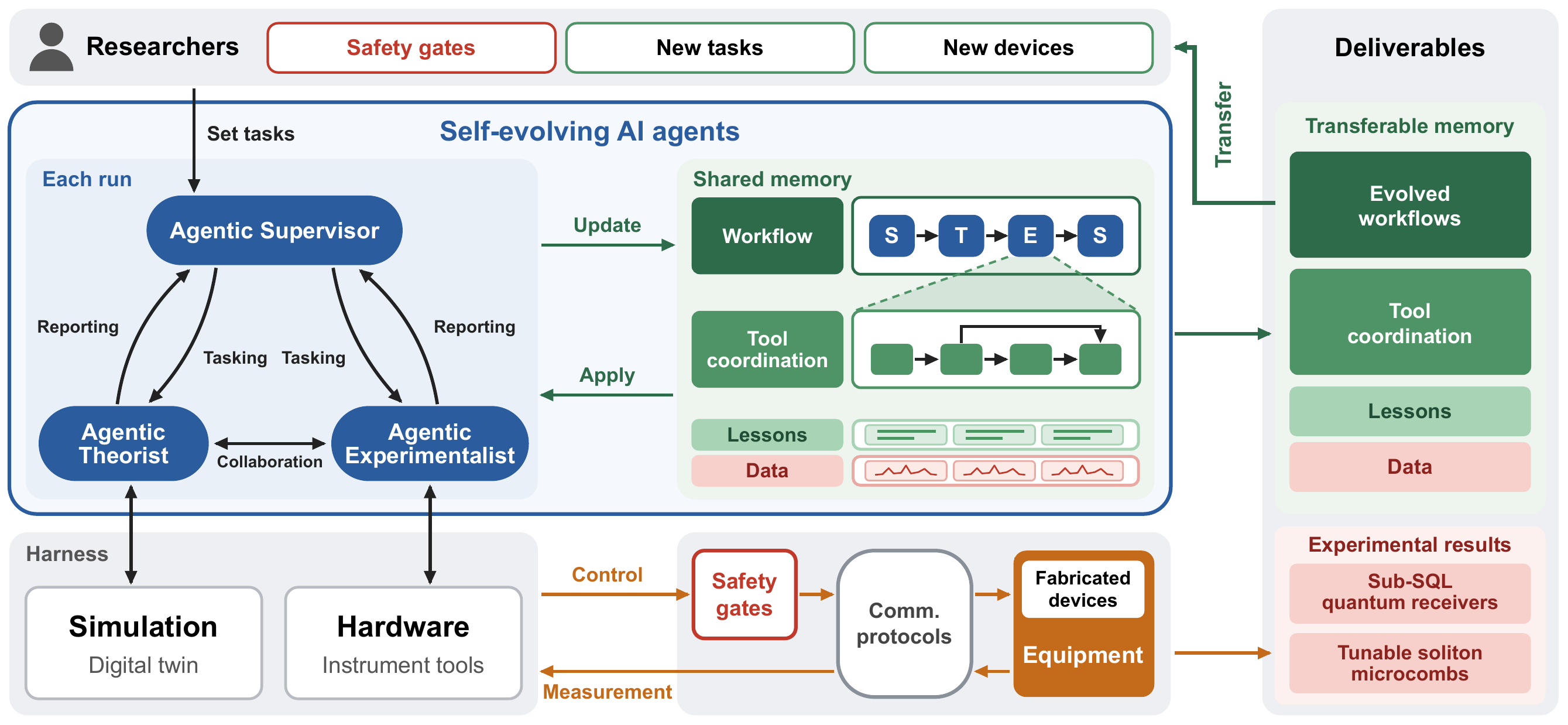}
    \caption{Framework for the self-evolving agents. Researchers set the tasks and the safety gates. In each run, an agentic supervisor (S) assigns work to an agentic theorist (T), which uses the simulation tools, and an agentic experimentalist (E), which uses the instrument tools. Both T and E report back to S. Control commands are first scrutinized at the safety gates before they are permitted to reach the equipment, and measurements return to the agents. Each run updates a shared memory, which holds know-how at three levels and data and which later runs apply: the workflow orders the steps taken by the agents, tool coordination specifies how the tools are combined within a step, and lessons record empirical observations; data record numerical results. The framework delivers experimental results and transferable memory, and this memory carries over to new tasks and new devices. Colors denote agents (blue boxes), know-how (green), data and experimental results (light red), the physical equipment including the fabricated devices (orange), researchers and the infrastructure they build (gray), and safety (red).}
    \label{fig:agent_framework}
\end{figure}

\section{Results}\label{sec:results}

\subsection{Turning trials into shared memory}
eSPIRIT couples three agents to a platform's simulation and instrument tools and to a persistent memory that they share (Fig.~\ref{fig:agent_framework}). Researchers set the objective and operating constraints, connect the tools through a harness [the software layer that gives the agents their tools, runs their calls, and records the results; Figs.~\ref{fig:agentic_receiver}(a) and~\ref{fig:agentic_solitons}(a)], and can seed the memory with prior data or a demonstration. They do not intervene during a session, except to carry out operations that the agents request and that cannot be performed remotely (Appendix~\ref{app:comparison}). The simulation harness holds the model of the platform (the digital twin of the receiver or the Ikeda map of the microcomb) and is used by the theorist. The hardware harness passes the experimentalist's commands through the safety gates to the instruments and returns the measurements. An \emph{agentic theorist} proposes candidate realizations---decision trees for the receiver and control sequences for the microcomb---and predicts their behavior in simulation. An \emph{agentic experimentalist} tests selected candidates on the apparatus and reports the measurements. An \emph{agentic supervisor} decides whether to continue modeling, request a measurement, or revise the strategy. The same roles, memory format, and workflow engine run on both platforms, while the tool interfaces differ.

The agents learn through two nested loops. Within a session, predictions are compared with measurements, and the supervisor uses the discrepancy to choose the next action. Between sessions, the supervisor distills the session record into entries of the memory, where an entry can be required to recur across sessions or to pass a researcher's review before later agents use it. The memory holds know-how at three levels, together with data (Fig.~\ref{fig:agent_framework}). \emph{Lessons} record empirical observations, such as relationships that hold under the conditions tested. The other two levels describe how the work is carried out. \emph{Tool coordination} records how to combine operations, for example, reoptimizing a decision tree's settings after changing its structure and before testing it on hardware. \emph{Research workflows} encode the stages of an investigation, and the conditions for moving between them, as a state graph that the supervisor follows in later sessions. Together, the three levels make up the agents' know-how. \emph{Data} record numerical results, such as measured spectra, calibrations, and simulated state maps.

Agents on a new task start from this memory, which holds distilled know-how and selected data rather than complete raw records. Given only basic tools, the agents combine them through tool coordination and link these steps into workflows, so that a sequence worked out in one session can be called as a single step in the next. The weights of the underlying language model stay fixed, while self-evolution acts only on the memory, including the workflow graph.

\subsection{Restructuring the receiver's decision logic}
\begin{figure}[p]
    \centering
    \includegraphics[width=0.8\linewidth]{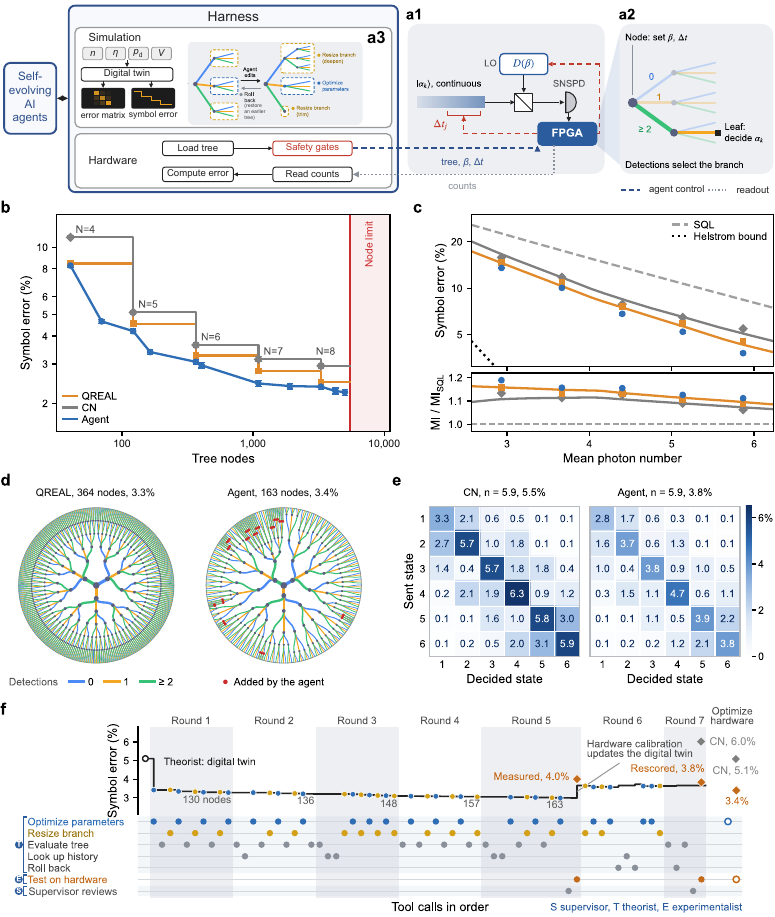}
    \caption{Adaptive quantum receiver optimized by agents. (a1) Physical implementation of the receiver. (a2) Its control logic, a decision tree. (a3) Tools that edit the tree. (b) Measured 6QAM symbol error versus the number of tree nodes at a mean photon number of $n=6.6$. CN and QREAL use full trees with $N$ intervals. Red line, limit of 5,460 nodes that we set for all receivers in (b). (c) Symbol error and mutual information (MI) relative to the SQL; colors as in (b). Dashed line, SQL for the detected photons. Points, experiment; lines, simulation. CN and QREAL used 364 nodes; the agents started with the number of nodes used by CN and used at most 727. At equal node count the advantage is shown in (b); (c) shows that it holds at every photon number. (d) Two trees from (b) with similar measured error. Distance from the center, cumulative interval length as a fraction of the pulse. Red, nodes added by the agents to a full 121-node tree. (e) Measured error matrices, $|P(j\,|\,k)-\delta_{j,k}|$ in percent, for sent state $k$ and decided state $j$, where $\delta_{j,k}$ is the Kronecker delta function. (f) Agent run that produced the tree structure in (d): simulated error after each tool call (line) and measured errors (diamonds; gray, 121-node CN tree). After the run, the setup was recalibrated and the tree's settings were reoptimized (open circles, agent tool calls after a final system calibration), as for the receivers with which it is compared, which were measured right after calibration. The last orange diamond is that tree measured again, as in (b) and (d). Settings were reoptimized before measuring (b) and (d). Error bars, 95\% confidence intervals.}
    \label{fig:agentic_receiver}
\end{figure}

Agents that optimized both the shape and the settings of the receiver's decision tree matched the best machine-learned receiver with one-third of its decision-tree nodes (Fig.~\ref{fig:agentic_receiver}).

The receiver [Fig.~\ref{fig:agentic_receiver}(a1)] aims to distinguish $M$ coherent states $\{|\alpha_k\rangle\}_{k=1}^M$ with as low a symbol error probability as possible. Here $M=6$ or 8 for quadrature-amplitude modulation, and $n$ is the mean photon number detected per symbol, averaged over the $M$ states. The reference is the standard quantum limit (SQL), the error of ideal heterodyne detection~\cite{Becerra2013}. The receiver divides each symbol into intervals. In interval $j$, the signal is displaced by $D(\beta_j)$, set by the amplitude and phase of a local oscillator combined with it on a highly transmissive beam splitter, and a superconducting nanowire single-photon detector (SNSPD; efficiency 0.9) registers detections over a duration $\Delta t_j$~\cite{Becerra2013,Cui2022}. A field-programmable gate array (FPGA) executes the strategy in real time as a decision tree [Fig.~\ref{fig:agentic_receiver}(a2)]: each detection outcome (zero, one, or at least two detections)~\cite{Becerra2015} selects a branch that sets $\beta$ and $\Delta t$ for the next interval, and each terminal node assigns a decoded symbol. A full tree with $N$ intervals therefore has $(3^{N}-1)/2$ nodes, not counting the terminal nodes (as throughout this paper), and the FPGA memory limits the size of the tree.

Earlier designs fix the shape of this tree and tune only its settings. Conditional nulling (CN) chooses each displacement to null the currently most likely state~\cite{Becerra2013}, and QREAL learns the settings of a full tree by machine learning~\cite{Cui2022}. Both improve only when a complete level is added, which triples the number of nodes. 

In eSPIRIT, the theorist agent learns to change the shape: working in a digital twin of the receiver that includes dark counts, detector dead time, and imperfect interference, it deepens, prunes, or resizes individual branches [Fig.~\ref{fig:agentic_receiver}(a3)], reoptimizes the settings at each node by gradient descent, and informs the supervisor agent which candidate decision trees are ready to be tested. The supervisor decides when a simulated improvement justifies a hardware test, because imperfections that the twin omits raise the measured error [Fig.~\ref{fig:agentic_receiver}(f)]. The experimentalist agent then loads a candidate decision tree onto the FPGA, sends each input state 28,800 times, and returns the measured probabilities $P(\mathrm{decided}\,|\,\mathrm{sent})$. For 6QAM, the agents began with tools but no memory and first built up their know-how in three sessions. With this memory, they then designed the trees measured here: in each session, they started from the largest full CN tree within a given node budget and reshaped it within one to two hours [tree in Fig.~\ref{fig:agentic_receiver}(d), session trace in Fig.~\ref{fig:agentic_receiver}(f)].

Because the agents had learned to add nodes branch by branch, their measured error fell steadily with tree size, whereas the errors of CN and QREAL fell in steps [Fig.~\ref{fig:agentic_receiver}(b)]. At $n=6.6$ and an equal size of 364 nodes, the agents' design had an error 6\% below that of QREAL and 16\% below that of CN. The agents matched the best QREAL tree within the node limit with one-third of its nodes (2.46\% with 1,093 nodes against 2.49\% with 3,280). The next full tree would triple the size again, whereas the agents kept adding single branches, and their error fell to 2.24\%, 10\% below that of the best QREAL tree and 57\% below the SQL, with detector inefficiency counted against the receiver.

The advantage held at every photon number tested [Fig.~\ref{fig:agentic_receiver}(c)]. For $n=2.9$--5.9, the agents' design, with about twice as many nodes, had a lower error and higher mutual information than CN and QREAL, and its mutual information exceeded the SQL by up to 19\%. At $n=5.9$, its error was 44\% below the SQL on the same basis.

In Fig.~\ref{fig:agentic_receiver}(d), each symbol follows one path from the center to the outer circle, where the state is decided. The color of each segment gives the number of detections, and its length gives the duration of the interval. In the full tree, all intervals are equally long and all paths have the same number of steps. The agents changed both: they adjusted the duration of each interval and added steps only on some paths.

The agents designed the structure of the tree adaptively, adding nodes where they were needed. With fewer than half the nodes, the agents' tree in Fig.~\ref{fig:agentic_receiver}(d) performed nearly as well as QREAL (3.40\% with 163 nodes against 3.27\% with 364). The gain was also shared by all input states: at $n=5.9$, each of the six was identified more reliably than with CN, and the largest error fell from 6.3\% to 4.7\% [Fig.~\ref{fig:agentic_receiver}(e)]. All designs were measured on the same hardware in the same session.

Figure~\ref{fig:agentic_receiver}(f) follows the session in which the agents grew the 163-node tree from a full 121-node CN tree. The first optimization of the whole tree yielded about 80\% of the improvement that the digital twin predicted; from then on, the theorist alternated between resizing single branches and reoptimizing them, and each edit added a small gain. After five rounds, the measured error was 4.0\%, and a measurement after two more rounds gave 3.8\%. A final calibration of the hardware and optimization of the settings brought the same tree to 3.4\%, 34\% below the 121-node CN tree under the same calibration (5.1\%). The memory that guided these sessions is examined later; agents on the 8QAM task inherited it.

\subsection{From one demonstration to a three-dimensional phase space}
\begin{figure}[p]
    \centering
    \includegraphics[width=0.66\linewidth]{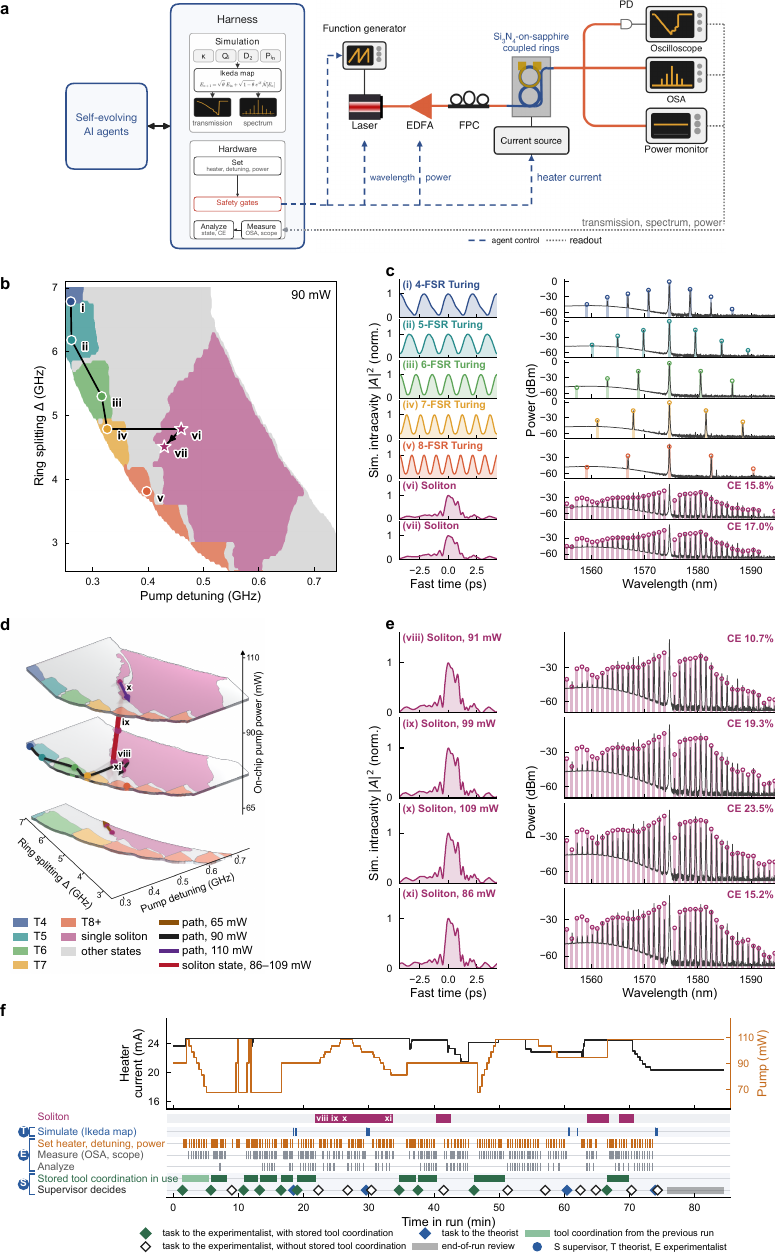}
    \caption{Agents explore the states of a coupled-ring Kerr microcomb in three dimensions. (a) Agents, harness, and setup. The agents set the pump detuning, the pump power, and the heater current, which sets the ring splitting $\Delta$. (b) Simulated state map at 90~mW on-chip pump power with the agents' path: Turing rolls of 4 to 7 FSR (i--iv) into solitons (vi, vii). (c) Simulated intracavity power (left) and measured spectra with matched simulated comb lines (circles) for the points in (b). (d) Simulated state maps at 65, 90, and 110~mW with the agents' paths; red, soliton state held from 91 to 109 and to 86~mW. (e) Simulated intracavity power and measured spectra with matched simulated comb lines, as in (c), for the solitons along the red path (viii--xi). For the solitons in (c) and (e), the simulated lines are scaled to the strongest measured line other than the pump, and the simulated pump line is not shown. (f) The run in (d, e) over time: heater current and pump power (top), soliton states (middle, purple bars, from each measured soliton spectrum to the next spectrum), and tool coordination and calls among agents (bottom); supervisor decisions (diamonds); stored tool coordination (green bars). CE, conversion efficiency.}
    \label{fig:agentic_solitons}
\end{figure}

Starting from a single human demonstration of one soliton, the agents extended their exploration to two dimensions, ring splitting and pump detuning, and then to a third, pump power (Fig.~\ref{fig:agentic_solitons}). Researchers set the goal of each run, and the agents worked out how to move between the states. Along the way, they optimized the conversion efficiency (CE) and stayed in the soliton state across pump powers without interruption.

The Kerr microcomb source in Fig.~\ref{fig:agentic_solitons}(a) consists of two coupled silicon nitride microrings on sapphire~\cite{AlHallak2026}. The main and auxiliary rings have free spectral ranges of 117.3 and 123.5~GHz, respectively. Near a resonance crossing, coupling between the rings produces locally anomalous dispersion in otherwise normally dispersive waveguides. A microheater on the auxiliary ring tunes the frequency offset between the two ring resonances and thereby changes the local dispersion. A tunable laser pumps the chip through an
erbium-doped fiber amplifier and a fiber polarization controller.

Through the hardware harness [Fig.~\ref{fig:agentic_solitons}(a)], the agents set the pump wavelength, pump power, and heater current. A function generator drives the laser's fine-tuning input for scans across a resonance. The agents acquire transmission traces from a photodiode connected to an oscilloscope, comb spectra from an optical spectrum analyzer, and output power from a power meter. They can also query a dual-ring Ikeda
map of the device to calculate transmission and comb spectra at the selected settings.

The agents first explored the two-dimensional phase space at an on-chip pump power of 90~mW. Figure~\ref{fig:agentic_solitons}(b) shows their path on a state map simulated with the Ikeda map: Turing rolls of increasing order line the low-detuning edge, and single solitons occupy a broad region at larger detuning. Raising the heater current narrows the ring splitting and increases the spacing of the Turing rolls~\cite{AlHallak2026}. By stepping the heater from 16.3 to 23.9~mA and adjusting the detuning each time, the agents converted a 4-FSR roll into 5-, 6-, and 7-FSR rolls in under three minutes without losing the comb; in a separate run, they also reached an 8-FSR roll (v). The number of periods in the simulated field and the spacing of the measured comb lines both follow the roll order [Fig.~\ref{fig:agentic_solitons}(c)].

From the Turing rolls, the agents found their way into a soliton. When the comb disappeared at a heater current of 24.7~mA, they stepped the detuning until the 7-FSR roll returned (iv), passed through an intermediate 2-FSR comb, and arrived at the soliton (vi). In simulation this state is a single pulse circulating in the ring, and its measured spectrum is a broad comb with lines one FSR apart [Fig.~\ref{fig:agentic_solitons}(c)]. The agents then turned from reaching the soliton to improving it: they lowered the heater current from 24.7 to 24.3~mA while keeping the soliton, and its CE rose from 15.8\% to 17.0\% (vi, vii). Each point was placed by matching its measured spectrum to the simulation (Appendix~\ref{app:spectra}).

Pump power adds the third dimension. In the simulated state maps at 65, 90, and 110~mW, the soliton region widens with power [Fig.~\ref{fig:agentic_solitons}(d)], and the agents reached solitons near all three powers. They also connected the maps: in one run, they stayed in the soliton state for about 11 minutes while raising the power from 91 to 109~mW and lowering it to 86~mW in steps of about 5~mW (red path), adjusting the detuning to follow the resonance. The four spectra in Fig.~\ref{fig:agentic_solitons}(e), taken along this path, all show the one-FSR line spacing, and the CE peaked at 23.5\% at 109~mW before falling to 15.2\% at 86~mW.

Figure~\ref{fig:agentic_solitons}(f) follows this run, which proceeded without human intervention. In 75 minutes, the supervisor assigned 25 tasks, 4 to the theorist and 21 to the experimentalist. Ten of them reused tool coordination that earlier runs had stored in memory, including the one that first reached the soliton. When the soliton was lost at lower power, the agents found their way back to it three more times and went on to explore other powers and heater currents. How this memory grew from one demonstration is examined later.

\subsection{Know-how made explicit}
\begin{figure}[p]
    \centering
    \includegraphics[width=0.94\linewidth]{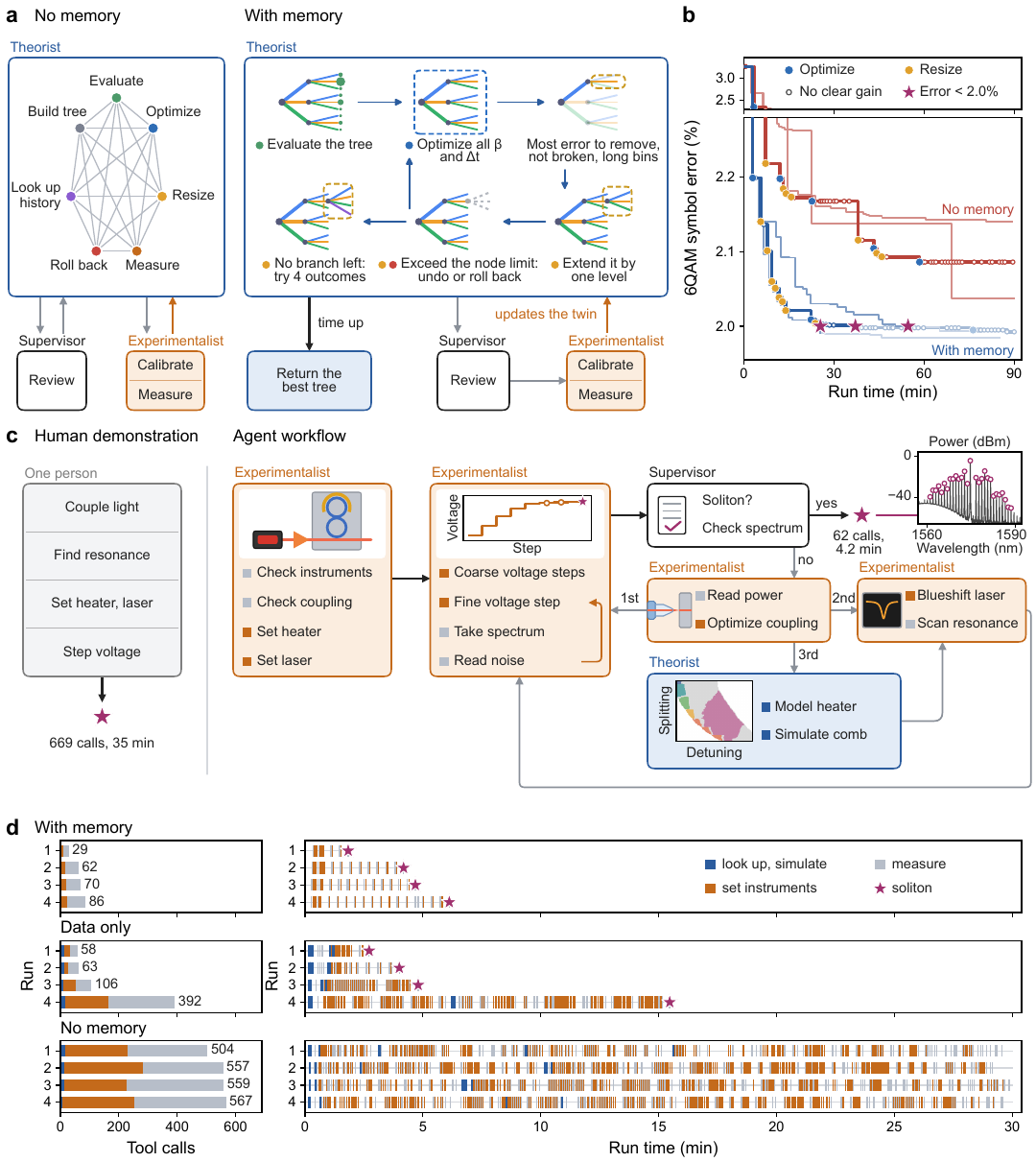}
    \caption{Memory from agents' own exploration and from human demonstration. (a) Receiver workflow without memory, in which any tool may follow any other, and with memory from earlier runs, without a human demonstration (simplified; trees are schematic). $\beta$, displacement; $\Delta t$, interval duration; dots, tool, named on the left. (b) Lowest simulated 6QAM symbol error in a run as a function of run time, for three runs with and three without memory, all from the same starting tree. Heavy lines, the run with the middle final error in each group, with its tool calls; filled markers, calls that clearly lowered the error; stars, error first below 2.0\%. (c) One human demonstration and the soliton workflow that the agents built from it and their own runs. Each box is one agent call, read from top to bottom; squares, kind of tool call as in (d). Workflow calls and time are the averages of the four runs with memory. (d) Tool calls and their times in twelve soliton runs. In data-only runs, agents were given the resonance wavelength and the heater calibration, which the memory holds as data. Runs ended at the soliton (star) or were terminated after 30~min.}
    \label{fig:agentic_workflow}
\end{figure}

The content of the memory is explicit: a design strategy for the receiver and a procedure for the microcomb. It can be read, checked, and reused, and it grew from two sources: for the microcomb from one human demonstration [Figs.~\ref{fig:agentic_workflow}(c) and~\ref{fig:agentic_workflow}(d)], and for the receiver from the agents' own runs, without any human demonstration [Figs.~\ref{fig:agentic_workflow}(a) and~\ref{fig:agentic_workflow}(b)]. On both platforms, agents that started with this memory did better on the same task, and in less time, than agents that started without it.

On the receiver, researchers did not demonstrate the task. Without memory, the theorist can call its tools in any order [Fig.~\ref{fig:agentic_workflow}(a), left], whereas the memory distilled from earlier runs turns them into a design strategy [Fig.~\ref{fig:agentic_workflow}(a), right]: evaluate the tree, optimize all its settings, find the branch with the most error to remove, extend it by one level, and optimize again. When the tree exceeds the node limit, the last step is undone, and when no branch is left to extend, the strategy tries nodes with four outcomes. The supervisor reviews the progress, and measurements by the experimentalist update the digital twin along the way.

With this strategy, the agents reduced the error faster and arrived at a lower final error. From the same starting tree, agents with memory brought the simulated error below 2.0\% in 25 to 55 minutes, whereas none of the three runs without memory got there in 90 minutes [Fig.~\ref{fig:agentic_workflow}(b)]. The final errors were 1.98--1.99\% with memory and 2.04--2.14\% without. Agents given only the workflow from the memory did equally well (1.99--2.00\%), so the gain came mainly from how the tools were combined and in which order.

In integrated photonics, the human demonstration followed a single path: couple the light, find the resonance, set the heater and the laser, and step the voltage that fine-tunes the laser until the soliton appears. Over later runs, the agents turned it into a workflow [Fig.~\ref{fig:agentic_workflow}(c)]. The experimentalist checks the instruments and the coupling, sets the heater and the laser, and steps the voltage, first coarsely and then finely, taking a spectrum with the optical spectrum analyzer and an intensity-noise reading with the photodiode at each fine step. The supervisor then checks whether the spectrum and the intensity noise show a soliton. If not, the agents try three things in turn: the experimentalist reads the power and optimizes the coupling; the experimentalist blueshifts the laser and scans the resonance again; the theorist computes new heater and laser settings from the heater model and the comb simulation. After each of them, the experimentalist steps the voltage again. With this workflow, the agents reached the soliton in 62 tool calls and 4.2 minutes on average.

To measure what the memory contributes, we asked agents to reach a soliton without telling them the exact resonance wavelength or the heater calibration [Fig.~\ref{fig:agentic_workflow}(d)]. All four runs with memory succeeded, in 1.8 to 6.1 minutes and without looking anything up or running a simulation. None of the four runs without memory succeeded within 30 minutes, despite more than 500 tool calls in each (two-sided Fisher's exact test, $p=0.029$). Agents that were given only these data (the resonance wavelength and the heater calibration) did reach the soliton, so the data supply what a person would otherwise have to tell them. Even against these agents, the runs with memory were more consistent and needed fewer tool calls, 29 to 86 against 58 to 392. In the runs with memory, about 60\% of the time was spent waiting for the optical spectrum analyzer to sweep.

The two experiments differ in nature, yet eSPIRIT learned from both. On the receiver, the memory holds a method of optimization rather than a fixed route [Fig.~\ref{fig:agentic_workflow}(a)], because the best branch to extend depends on the task and on the tree. Agents that applied this method worked consistently: all three runs with memory began by extending the same four branches and ended with nearly the same tree. In integrated photonics, a procedure can often be fixed once it has been explored. Once the route to the soliton was in memory [Fig.~\ref{fig:agentic_workflow}(c)], the agents no longer spent a run looking for it. They started from the soliton and explored further dimensions, such as pump power [Fig.~\ref{fig:agentic_solitons}(d)].

\subsection{Know-how that carries over}
\begin{figure}[p]
    \centering
    \includegraphics[width=0.82\linewidth]{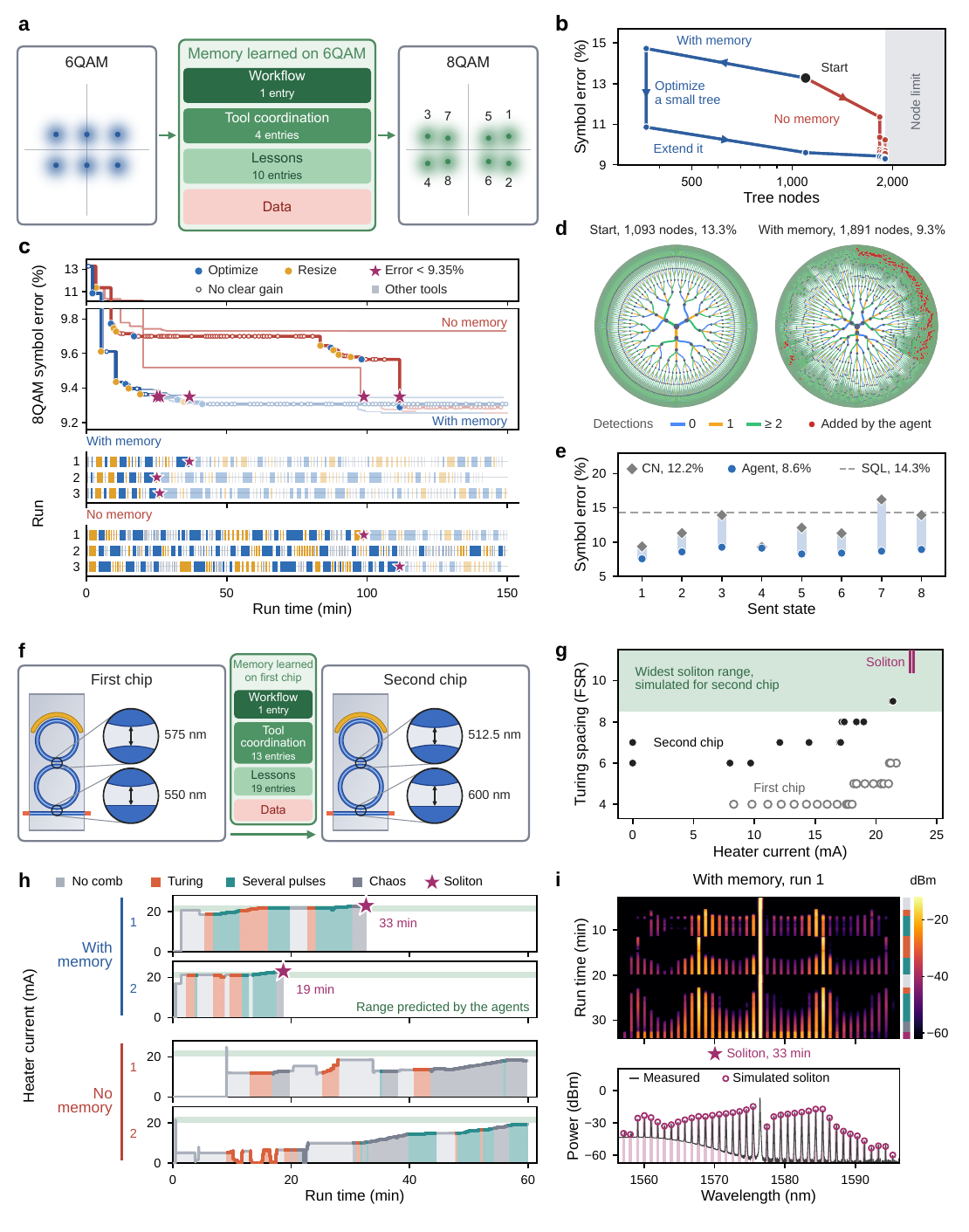}
    \caption{Cross-task and cross-device know-how transfer. (a) The memory learned on 6QAM and used for 8QAM, including three levels of know-how and data. (b) Simulated symbol error versus the number of tree nodes in the six runs. Gray area, above the limit of 1,893 nodes that we set for these runs. (c) Top: Lowest simulated 8QAM symbol error in a run as a function of run time, for three runs with and three without the 6QAM memory, all from the same starting tree. Heavy lines, the run with the middle final error in each group, with its tool calls; filled markers, calls that clearly lowered the error; stars, error first below 9.35\%. Bottom: tool calls and their times in the six runs. (d) Starting tree and a tree designed with memory, drawn as in Fig.~\ref{fig:agentic_receiver}(d). (e) Measured symbol error for each sent state, numbered as in (a), for a full tree with 9,841 nodes, larger than the trees in (d). The simulated error of the full tree is 8.8\%, and the difference from the measured 8.6\% is within the 4\% scatter between model and measurement (Appendix~\ref{app:twin}). (f) Two microcomb chips with different coupling gaps. (g) Line spacing of the Turing rolls versus heater current on the two chips. (h) Heater current in the runs on the second chip, with and without memory. Colors, comb state. (i) Spectra during the first run with memory, and the spectrum of the soliton.}
    \label{fig:transfer_enhancement}
\end{figure}

Memory built on one task also speeds up the next. We gave the agents the memory learned on 6QAM and asked them to design a receiver for 8QAM [Fig.~\ref{fig:transfer_enhancement}(a)], whose eight states are harder to tell apart. From the same starting tree, with a simulated error of 13.3\%, all three runs with this memory brought the error below 9.35\% in 25 to 37 minutes [Fig.~\ref{fig:transfer_enhancement}(c)]. Without memory, two of the three runs needed 99 and 112 minutes, and the third did not get there in 150 minutes.

The difference lay in how the agents began. With memory, they optimized the displacements, the intervals, and the pulse length together within the first three minutes and only then extended the tree branch by branch [Figs.~\ref{fig:transfer_enhancement}(b) and~\ref{fig:transfer_enhancement}(d)]. Without it, they first enlarged the tree and discovered this combined optimization after 20 to 48 minutes. Given enough time, agents without memory could catch up: the best run in each group ended at 9.26\%. What the memory carries over is a faster and more reliable route to a good design.

The gain predicted by the simulation held in the experiment. The optimized tree reached a measured error of 8.6\%, against 12.2\% for a CN tree of the same size measured in the same batch [Fig.~\ref{fig:transfer_enhancement}(e)]. This error was 40\% below the SQL, with detector inefficiency counted against the receiver.

Know-how also carries over to another device [Fig.~\ref{fig:transfer_enhancement}(f)]. On a second chip with different coupling gaps, the pump resonance lies 1.8~nm away and a similar heater current gives Turing rolls of a different order. Starting with the memory from the first chip, the agents reached various combs but no soliton in five preliminary runs. The agents evolved their memory from these runs, and the next two runs, which started from the evolved memory, both reached a soliton, after 19 and 33 minutes [Fig.~\ref{fig:transfer_enhancement}(h)]. The measured spectrum agrees almost perfectly with the simulation [Fig.~\ref{fig:transfer_enhancement}(i)].

The preliminary runs showed the agents how the line spacing changes with heater current on this chip, from 6 or 7~FSRs without heating to 9~FSRs at 21~mA [Fig.~\ref{fig:transfer_enhancement}(g)]. In the simulation, the soliton exists over the widest range of detuning where the rolls are 9 to 11~FSRs apart, so the agents worked at higher currents and raised the current until the soliton formed. In the first run, they lost the comb twice and started again before they succeeded [Fig.~\ref{fig:transfer_enhancement}(i)]. Without memory, agents given the same goal, instructions, and simulation did not reach a soliton in two 60-minute runs.

\section{Discussion}\label{sec:discussion}

The agents learned more than numbers. What they carried from one session to the next was mainly a way of working, broken down into which operations to combine, in which order, and when to check the result. The receiver shows this most clearly. Agents given only the workflow reached nearly the same error as agents given the complete memory, and the memory built on 6QAM sped up the design for 8QAM, although it contains no 8QAM data. In the microcomb experiment, the data mattered more, because the soliton exists only in a small range of heater current and detuning, and agents given only the data also succeeded on the first chip. Even then, the agents with memory needed fewer tool calls, which suggests that the procedure helps as well (Fig.~\ref{fig:agentic_workflow}{\color{blue}d}). On the second chip, the old data no longer applied directly, but the procedure did, and the agents reached the soliton once they had evolved their memory with runs on the new chip. The simulation of this chip was only approximate, and agents with and without memory both had it, but only those with memory reached the soliton. Much of the know-how thus lies in knowing what a model can be trusted for and what must be measured. The memory provides what an experienced colleague would pass on: the data and the know-how to use them.

The know-how that the agents acquired is explicit, so both people and other models can use it. It is written in plain language and kept outside the language model. Researchers can read it, correct it, and trace every entry back to the measurements that support it, which is not possible for experience stored in the weights of a model. Nor is it tied to the model that wrote it. The receiver memory was distilled with Claude Opus 5.5 as the supervisor, and the agents that later used it ran entirely on Qwen3.6, a locally hosted model with 27 billion parameters. Experience gathered with a more capable model can thus guide a model that a laboratory runs on its own computer.

As laboratories become automated~\cite{Burger2020,Szymanski2023,Zheng2025,Kanda2022}, the bottleneck in experimental science shifts from performing experiments to deciding which experiments to perform. eSPIRIT addresses this bottleneck by separating the strategy of experimentation from the apparatus: researchers supply the tools that define what can be controlled and measured, and the agents learn a strategy for exploring the resulting parameter space. The framework could therefore extend to other programmable experiments that search a high-dimensional parameter space through sequential decisions, for example thin-film epitaxy, chemical synthesis, and stem-cell differentiation. With a shared, evolving memory, strategies acquired on one platform can be inherited by others, and exploration can scale across many platforms in parallel.

Exploration across many platforms would generate data at a scale beyond the reach of individual researchers, opening a path to extending self-evolution from the memory, as demonstrated here, to the tools and the language model itself. With the accumulated data, and under the oversight of researchers, agents could refine the entire toolset, from instrument control and data analysis to simulation, where a digital twin trained on extensive measurements could capture hardware imperfections that are difficult to model from first principles. More capable tools could in turn enable more informative experiments and yield better data, establishing a feedback loop between the agents and their tools. As data accumulate across platforms, and even across disciplines, they could also be used to train LLMs. The harness records actions, parameters, and outcomes in a uniform format and preserves the failed attempts that rarely appear in the literature~\cite{Raccuglia2016,StriethKalthoff2022}, allowing data from different sources to be combined for training. With sufficient data, an LLM could acquire general experimental judgment that no single platform can teach and apply this judgment to entirely new experiments, while the evolving memory supplies the know-how specific to each apparatus. Autonomous testbeds could therefore serve both as instruments of discovery and as a source of experimental data for the next generation of AI.

\section{Conclusions}\label{sec:conclusion}

We have shown that AI agents can acquire experimental know-how from their own work, record it in a form that people can read, and pass it on to other agents. The advantage is clear in both experiments. In a quantum receiver for 6QAM, the agents matched the best machine-learned design with one-third of its decision-tree nodes and, by growing the tree further, reached an error 57\% below the SQL. The memory built on this task sped up the design for 8QAM, where the optimized receiver had an error 29\% below that of the best conventional design and 40\% below the SQL. In a coupled-ring microcomb, the agents started from a single human demonstration and explored the comb states in three dimensions. With memory, they reached a soliton within about six minutes in all four runs, whereas without memory, none of four runs succeeded in 30 minutes. With the memory extended on a second chip, they reached a soliton there in 19 and 33 minutes. Experimental know-how has so far moved mainly with people. Once agents write it down, it can accumulate from one experiment to the next, and it could be shared between laboratories in the same way.

\begin{acknowledgments}
This work is supported by National Science Foundation Grant Nos. 2317471 and 2330310 and the University of Michigan.
\end{acknowledgments}

\section*{Disclosure of AI use}
The AI agents studied in this work are described in Appendix~\ref{app:agents}. The authors also used Claude (Anthropic) to write code, analyze data, prepare figures, and draft and edit the manuscript. Codex (OpenAI) was used to develop an early version of the experimental harness. The authors directed these uses, reviewed and revised all AI-assisted text, verified its scientific accuracy, and take full responsibility for the content of this article.

\appendix

\section{Agent framework and memory}\label{app:agents}
eSPIRIT is implemented as a set of LLM agents that run the simulations and operate the laboratory instruments through tool calls. Each agent is defined by its role, its instructions, and the tools it may use: the theorist has access to simulation, optimization, and data analysis, the experimentalist to instrument control, measurement, and data acquisition, and the supervisor to the session record and the shared memory. At each step, an agent receives the objective, the current state of the task, and the relevant memory entries and responds with a tool call. The harness checks the call against the limits of the hardware, records the arguments and the time, executes it, collects the outcome, and returns the result. These checks are the safety gates of Fig.~\ref{fig:agent_framework}, and they act at two levels. The instrument server enforces hard limits that only a researcher can change; for the microcomb, the heater current is limited to 25~mA, the laser power to 10~mW, the output of the waveform generator to $\pm$1.1~V, and each step of the piezo stage to 1~V. In addition, the configuration of each run caps the amplifier setpoint (at 400~mW in the runs reported here) and lists the calls that the agents may make to switch on or raise optical or electrical power; any other such call is refused and reported to the supervisor. A session ends when the objective is met or the time budget is exhausted.

Both experiments follow the same cycle: the theorist proposes, the experimentalist executes, and the supervisor evaluates the outcome, decides how to proceed, and updates the memory. The order of these steps is not built into the framework. It is described by the workflow, a state graph stored in memory whose nodes are tasks for one of the agents and whose edges carry the conditions for moving to the next task. The workflow therefore adapts to the experiment. A receiver design is developed mainly in simulation, and each hardware test takes several minutes, so the theorist completes several rounds of optimization between evaluations. A round consists of up to ten tool calls, guided by the simulated error of the current tree, a ranking of the nodes by the error that an additional level could remove, and the results of previous rounds; every third round is reserved for combinations of tools that have not been tried before. After five rounds, or two without improvement, the supervisor reviews the record, and the experimentalist calibrates the receiver and measures the selected trees. The microcomb, in contrast, responds within seconds, so the supervisor evaluates the outcome of every task before assigning the next one, mostly to the experimentalist. The receiver agents ran on Qwen3.6, a locally hosted model with 27 billion parameters, with Claude Opus 5.5 as the supervisor in the sessions that built the receiver memory. The microcomb agents ran on Claude Opus 5.5 (supervisor) and Claude Sonnet 5.5 (theorist and experimentalist).

Each memory entry states a result or procedure, the conditions under which it was obtained, and the recorded steps that support it. The supervisor builds the memory: it reviews the record and proposes new entries, or revisions of existing ones, at every level, each with the steps that support it. One entry for the receiver, for example, states that shortening the optical pulse reduces the error by limiting the accumulation of dark counts, but yields no further gain below about 4~$\mu$s. An entry for the microcomb specifies that a spectrum must be acquired at every step of the detuning sweep near resonance, because the photodiode signal alone does not show which comb state has formed. The receiver memory was built in three one-hour sessions that combined the digital twin with tests on the receiver hardware, run one after another so that each started from the memory left by the previous one. Each session started from a conditional-nulling tree with six intervals and three outcomes per interval. The theorist, Qwen3.6, worked in rounds of up to ten tool calls, choosing among building, resizing, optimizing, evaluating, and rolling back the tree and looking up earlier rounds. The starting workflow prescribed no sequence of tools: each round had to try a combination of tools, order, and main arguments that no earlier round of the session had used. After every five rounds the supervisor, Claude Opus 5.5, reviewed the record and proposed lessons and a revised workflow, and the following rounds used the revision. The agents cannot edit their own tools. A researcher therefore improved the optimization tool, which now chooses its own learning rate and runs to convergence, and the resizing tool, which now keeps the optimized settings of a branch. Seven of the 17 recorded lessons concerned the old tools and no longer applied, such as those on choosing the learning rate and on reoptimizing after a resize. Claude Code, called separately as the supervisor, removed the seven tool-related lessons and, together with the researcher, revised the workflow into the version used in Figs.~\ref{fig:agentic_workflow}(b) and~\ref{fig:transfer_enhancement}(b). All workflow versions will be included in the public data release. The microcomb memory was initialized from one demonstration, in which a researcher decided every step. The demonstration lasted 216 minutes, of which 35 minutes were spent on the operations themselves; Fig.~\ref{fig:agentic_workflow}(c) gives the latter. After each later run the supervisor reviewed the record; of the 114 entries in this memory, 78 were distilled in this way from the agents' own sessions. For the second chip, the supervisor condensed the records from the first chip into a new memory with 33 current entries [Fig.~\ref{fig:transfer_enhancement}(f)]. In the runs of Figs.~\ref{fig:agentic_receiver}(f) and~\ref{fig:agentic_solitons}(f) the memory did not change; Figs.~\ref{fig:agentic_workflow}(a) and~\ref{fig:agentic_workflow}(c) show the workflows used in the comparison runs.

\section{Receiver hardware and calibration}\label{app:receiver}
The receiver is an all-fiber interferometer at 1550~nm with real-time feedback from an FPGA. Light from a continuous-wave laser is divided into a signal arm and a local-oscillator (LO) arm, which recombine on a 99:1 beam splitter in front of the SNSPD. An amplitude and a phase modulator in the LO arm, both driven by the FPGA, set the displacement. Because the detection probabilities depend only on the relative phase of the two arms, the phase modulator also encodes the phase of the input state: at a node with displacement $\beta_j$, it applies $\arg\beta_j-\arg\alpha_k$ for the input state $\alpha_k$. The two 6QAM states of smaller amplitude contain one-fifth of the photon number of the other four and are prepared by adding 7~dB of attenuation in front of the detector and raising the LO relative to the signal accordingly. Each input state is therefore measured separately, with 28,800 symbols sent at a symbol rate of 5~kHz, whereas the decision tree and the assignment of decoded symbols are identical for all states.

The FPGA counts detections in steps of 8~ns. At the end of each interval it selects the next node according to the number of detections and waits 2.4~$\mu$s for the modulators to settle. An interval can last from 64~ns to 32.8~$\mu$s, and the memory holds up to 16,383 nodes. In Fig.~\ref{fig:agentic_receiver}(b), we set a limit of 5,460 nodes for all receivers. The optimized 8QAM tree in Fig.~\ref{fig:transfer_enhancement}(e) is a full tree with 9,841 nodes, whose settings the agents optimized together. The receiver was calibrated automatically before each batch of trees. The signal was attenuated until the mean photon number detected per symbol reached the intended $n$ to within 0.5\%; $n$ thus already includes the loss of the detector. The routine then measured the interference visibility and the drift of the LO and converted the trees into modulator voltages with the updated values. All trees in Fig.~\ref{fig:agentic_receiver}(b) were measured in one batch, and the three designs at each photon number in Fig.~\ref{fig:agentic_receiver}(c) shared one calibration.

\section{Digital twin and optimization}\label{app:twin}
The theorist evaluates candidate trees in a numerical model of the receiver. At every node, the model calculates the probabilities of the detection outcomes from the light that reaches the detector during the interval, $|s|^2+|d|^2+2V\,\mathrm{Re}(s^{*}d)$, where $s$ and $d$ are the amplitudes of the signal and the displacement and $V=0.9932$ is the interference visibility, the median of 71 calibrations. It includes dark counts at a rate of $1.4\times10^{3}$ counts per second, a detector dead time of 32~ns, and a maximum LO power of eight times the signal power. Propagating these probabilities through the tree gives the symbol error directly, without random sampling. The simulated curves in Fig.~\ref{fig:agentic_receiver}(c) use the measured dead time of 37~ns and a random error of 6.1\% in the LO amplitude at each node, fitted to the data.

The settings of a tree, namely the displacements and the durations of the intervals, are optimized by gradient descent on the simulated symbol error, using the Adam algorithm~\cite{Kingma2015}. The length of the pulse is optimized together with them, because it balances two errors: a longer pulse collects more dark counts, whereas a shorter one raises the photon rate and saturates the detector. The structure of the tree is changed in separate steps, by adding or removing levels of a branch or by changing the number of outcomes distinguished at a node, between two and four. To identify the branches worth extending, the model ranks the nodes by the difference between the error of the branch below them and the Helstrom bound~\cite{Helstrom1969} for its two most likely states. Trees that exceed the memory of the FPGA or contain intervals that are too short are rejected.

\begin{figure}[tb]
    \centering
    \includegraphics[width=1\linewidth]{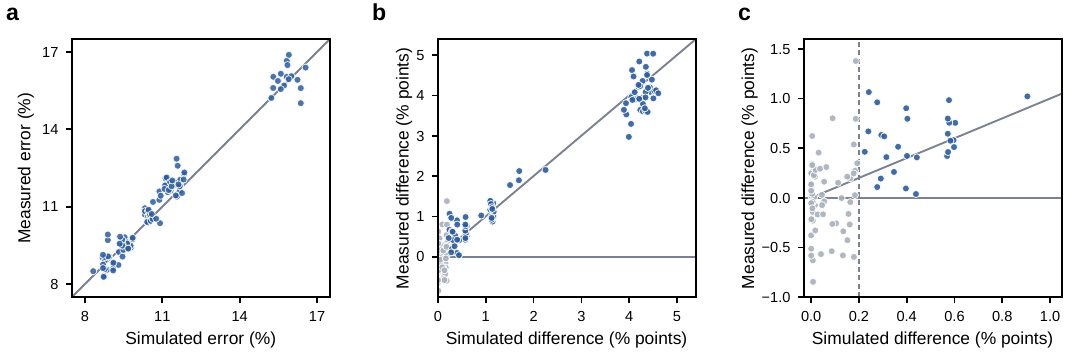}
    \caption{Digital twin and measurement for 8QAM trees. (a) Measured and simulated symbol error in 115 measurements of 57 trees. (b) Measured and simulated difference in error between two trees measured in the same batch, and (c) the same for small differences. Lines, equal values; gray, simulated difference below 0.2 percentage points.}
    \label{fig:ed_twin}
\end{figure}

We tested the model against 115 measurements of 57 different 8QAM trees (Fig.~\ref{fig:ed_twin}). The relative deviation of the measured error from the simulated error was 4\% (root mean square), and the measured error was on average 1.7\% higher. Between trees measured in the same batch, simulation and experiment agreed on the better tree in all 90 pairs whose simulated errors differed by at least 0.2 percentage points.

\section{Reference receivers and error analysis}\label{app:reference}
We compared the agents' designs with two receivers based on full trees. In conditional nulling (CN), the pulse is divided into intervals of equal duration, and the displacement at every node nulls the state that is most likely given the previous detections. QREAL starts from the same tree and optimizes the displacements but keeps the equal intervals. Both used 8~$\mu$s of detection time per symbol. The agents also optimized this time, which ranged from 3.1 to 7.0~$\mu$s in the measured trees.

The symbol error was averaged over the input states, which were taken as equally likely. Its error bars are 95\% Wilson intervals. The mutual information was calculated from the measured probabilities $P(\mathrm{decided}\,|\,\mathrm{sent})$. The SQL is the symbol error of ideal heterodyne detection followed by a maximum-likelihood decision. To count detector inefficiency against the receiver, we evaluated the SQL at $n/0.9$, the mean photon number before detection.

\section{Microcomb setup and simulation}\label{app:microcomb}
The rings were patterned in 500-nm-thick stoichiometric silicon nitride on $c$-plane sapphire and covered by 3~$\mu$m of silicon dioxide, following the process of Ref.~\cite{AlHallak2026}, modified from that of Ref.~\cite{ShuaiACS25}. Both microrings use 2.2-$\mu$m-wide single-mode waveguides, with radii of 200~$\mu$m (main) and 190~$\mu$m (auxiliary). The bus waveguide has the same width as the rings. The gap between the bus waveguide and the main ring is 550~nm in the first device and 600~nm in the second; the gap between the main and auxiliary rings is 575 and 512.5~nm, respectively [Fig.~\ref{fig:transfer_enhancement}(f)].

The chip is pumped by a tunable continuous-wave laser (Santec TSL-770), which is amplified and coupled into the chip through a lensed fiber on a piezo stage. The laser wavelength is set coarsely by the laser itself and tuned finely by a voltage from the function generator. Of the light collected at the output, 81\% goes to the power meter, 9\% to the optical spectrum analyzer, and 10\% to the photodiode. The on-chip pump power was obtained from the measured output of the amplifier and an input coupling efficiency of 35\%, derived from the total transmission of the chip under the assumption that both facets couple equally. The fiber coupling drifts over tens of minutes. During a session the agents can realign the input fiber with the piezo stage, whereas the polarization and the output coupling are adjusted by hand.

The coupled rings were simulated with an Ikeda map~\cite{Xue2019}. In each round trip, the field $A_a$ of the main ring first exchanges light with the bus waveguide,
\begin{equation}
A_{\mathrm{out}}=\sqrt{1-\theta_1}\,A_{\mathrm{in}}+i\sqrt{\theta_1}\,A_a,\qquad A_a\rightarrow\sqrt{1-\theta_1}\,A_a+i\sqrt{\theta_1}\,A_{\mathrm{in}},
\end{equation}
and, half a circumference later, with the field $A_b$ of the auxiliary ring,
\begin{equation}
A_{a,b}\rightarrow\sqrt{1-\theta_2}\,A_{a,b}+i\sqrt{\theta_2}\,A_{b,a}.
\end{equation}
Between the couplers, each field ($j=a,b$) propagates according to
\begin{equation}
\frac{\partial A_j}{\partial z}=\left[-\frac{\alpha}{2}-i\delta_j-d_j\frac{\partial}{\partial T}-\frac{i\beta_{2,j}}{2}\frac{\partial^2}{\partial T^2}+\frac{\beta_{3,j}}{6}\frac{\partial^3}{\partial T^3}+i\gamma_j|A_j|^2\right]A_j,
\end{equation}
where $z$ is the position along the ring, $T$ is the time in the frame of the main ring, $\alpha$ is the loss, $\beta_{2,j}$ and $\beta_{3,j}$ are the second- and third-order dispersion, and $\gamma_j$ is the Kerr coefficient. The detunings are $\delta_a=2\pi\Delta f/(L\,\mathrm{FSR}_a)$ and $\delta_b=2\pi(\Delta f+\Delta)/(L\,\mathrm{FSR}_b)$, with the pump detuning $\Delta f$, the ring splitting $\Delta$, and the circumference $L$ of the main ring. The coefficients $d_a=0$ and $d_b=(1/\mathrm{FSR}_b-1/\mathrm{FSR}_a)/L$ account for the different round-trip times of the two rings. The coupling coefficients are $\theta_1=\kappa_{\mathrm{ex}}/\mathrm{FSR}_a$ and $\theta_2=(\kappa/\mathrm{FSR}_a)^2$. Quantum noise was added to the input field in every round trip. The propagation equation was solved with a fourth-order Runge--Kutta method in the interaction picture~\cite{Hult2007}, using the parameters in Table~\ref{tab:ed_sim}.

\begin{table}[tb]
    \caption{Simulation parameters of the coupled rings. Shared by both device simulations: bus coupling $\kappa_{\mathrm{ex}}/2\pi=65.6$~MHz, pump wavelength 1575~nm, on-chip power 65, 90, and 110~mW. The coupling rate between the rings was set to $\kappa/2\pi=1.283$~GHz for device 1 (575-nm auxiliary gap) and $\kappa/2\pi=1.532$~GHz for device 2 (512.5-nm auxiliary gap).}
    \label{tab:ed_sim}
    \begin{ruledtabular}
    \begin{tabular}{lcc}
        Parameter & Main ring & Auxiliary ring \\
        \hline
        Radius ($\mu$m) & 200.04 & 190.05 \\
        FSR (GHz) & 117.34 & 123.51 \\
        Second-order dispersion $\beta_2$ (ps$^2$/km) & 513.2 & 513.4 \\
        Third-order dispersion $\beta_3$ (ps$^3$/km) & $-1.717$ & $-1.724$ \\
        Kerr coefficient $\gamma$ (W$^{-1}$\,m$^{-1}$) & 0.605 & 0.605 \\
        Loss $\alpha$ (m$^{-1}$) & 3.18 & 3.18 \\
    \end{tabular}
    \end{ruledtabular}
\end{table}

For the state maps, the pump detuning was swept across the resonance over 600,000 round trips at each ring splitting. A simulated state was classified as a Turing roll of order $k$ if it was stable with $k$ periods per round trip and as a single soliton if it was stable with a single pulse. The measured states were placed on the maps by estimating the ring splitting from the heater current and then finding the simulated spectrum that best matched the measured comb lines.

\section{Identification of solitons and conversion efficiency}\label{app:criteria}
A soliton is identified by four criteria: a complete comb with a line spacing of one FSR, no periodic modulation of the line powers, a smooth spectral envelope, and low intensity noise. A single pulse in the ring produces a line at every FSR, with powers that vary smoothly from line to line. A Turing roll with $N$ peaks in the ring has lines only every $N$ FSRs. In an intermediate state, the comb is complete, but the line powers are still modulated with a period of $N$ lines. The spectrum of a chaotic comb can be both complete and smooth, but the comb power fluctuates, which the photodiode measures as intensity noise. A breathing soliton shows the same intensity noise. Multiple solitons in the ring lead to missing comb lines.

\begin{figure}[tb]
    \centering
    \includegraphics[width=0.72\linewidth]{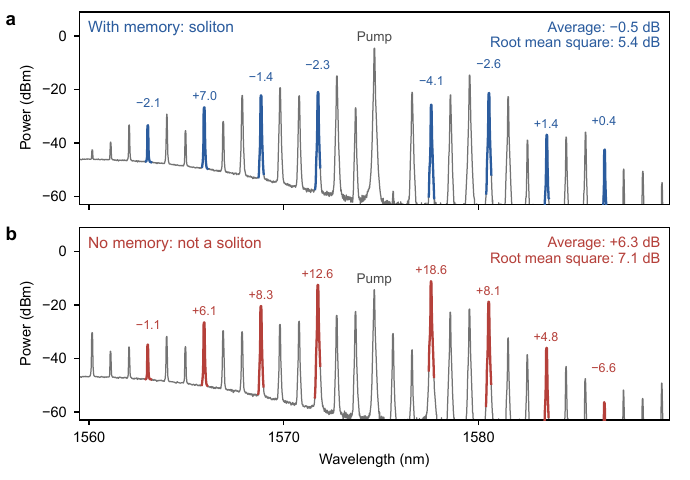}
    \caption{Spectra that meet and do not meet the soliton criteria. (a) The spectrum with which a run with memory reached the soliton. (b) A spectrum from a run without memory. Both combs are complete and have low intensity noise. Every third line from the pump is colored. The number above each colored line is its power relative to the mean of the two neighboring lines, in dB. The top right gives the average of the eight numbers (periodic-modulation test, limit 5~dB) and the root mean square over all lines used in the smoothness test (limit 6~dB). The spectrum in (b) fails both tests.}
    \label{fig:ed_criteria}
\end{figure}

In Fig.~\ref{fig:agentic_workflow}(d), the criteria were applied automatically with fixed thresholds. The comb counts as complete if at least 21 of 23 lines within 12 FSRs of the pump are at least 6~dB above the noise floor next to the line. The first line on the long-wavelength side of the pump is not counted, because this device suppresses it. In the periodic-modulation test, for each $N$ from 2 to 6, every $N$th line from the pump must be on average less than 5~dB stronger than the mean of its two neighboring lines. In the smoothness test, the envelope counts as smooth if the difference between each line and the mean of its two neighboring lines has a root mean square below 6~dB. The pump, the suppressed line, and the lines next to them are left out of the smoothness test. During the runs, the agents used the periodic-modulation test. The smoothness test was added afterwards, and both tests gave the same result for every run in Fig.~\ref{fig:agentic_workflow}(d). The noise counts as low if the standard deviation of the photodiode signal is below 2.5\% of its mean. Figure~\ref{fig:ed_criteria} compares a spectrum that meets the criteria with one that does not.

The conversion efficiency is the total power of all comb lines except the pump, divided by the pump power measured with the laser far from resonance.

\section{Comparison of soliton spectra with the simulation}\label{app:spectra}
We assigned the states in Fig.~\ref{fig:agentic_solitons} by comparing the measured spectra with the simulated ones. The Turing rolls were identified directly from their line spacing. To place a spectrum on the state map, we first estimated the ring splitting from the heater current. The light in the rings also heats them and changes the splitting, so we started from this estimate and searched for the simulated state of the same type whose comb lines agreed best with the measured lines. The soliton spectra agree with the simulation in overall shape, including the asymmetry about the pump and the suppressed line next to it. On the second chip, which has a higher quality factor, the measured soliton spectrum agrees with the simulation line by line [Fig.~\ref{fig:transfer_enhancement}(i)].

\section{Comparison experiments and human involvement}\label{app:comparison}
The value of the memory was assessed by repeating the same task with and without it, while the language models, tools, and objective were kept identical (Table~\ref{tab:ed_runs}).

\begin{table}[tb]
    \caption{Runs compared in Figs.~\ref{fig:agentic_workflow} and~\ref{fig:transfer_enhancement}. Times in minutes.}
    \label{tab:ed_runs}
    \begin{ruledtabular}
    \begin{tabular}{lllccl}
        Task & Group & Model & Limit & Reached & Time to target \\
        \hline
        Soliton & With memory & Claude & 30 & 4 of 4 & 1.8, 4.2, 4.7, 6.1 \\
         & Data only & Claude & 20 & 4 of 4 & 2.7, 4.0, 4.8, 15.5 \\
         & No memory & Claude & 30 & 0 of 4\footnotemark[1] & -- \\
        \hline
        Second chip & With memory & Claude & 60 & 2 of 2 & 19, 33 \\
         & No memory & Claude & 60 & 0 of 2 & -- \\
        \hline
        6QAM, below 2.0\% & With memory & Qwen3.6 & 90 & 3 of 3 & 25, 37, 55 \\
         & Workflow only & Qwen3.6 & 90 & 3 of 3 & 31, 48, 89 \\
         & No memory & Qwen3.6 & 90 & 0 of 3 & -- \\
        \hline
        8QAM, below 9.35\% & With 6QAM memory & Qwen3.6 & 150 & 3 of 3 & 25, 26, 37 \\
         & No memory & Qwen3.6 & 150 & 2 of 3 & 99, 112 \\
    \end{tabular}
    \footnotetext[1]{Three runs reached a complete comb that failed both the periodic-modulation test and the smoothness test.}
    \end{ruledtabular}
\end{table}

\begin{figure}[tb]
    \centering
    \includegraphics[width=0.55\linewidth]{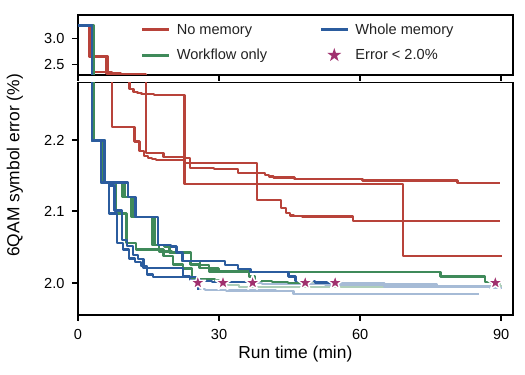}
    \caption{6QAM runs with the workflow only. Lowest simulated 6QAM symbol error in a run as a function of run time, for three runs each without memory, with only the workflow, and with the whole memory. Stars, error first below 2.0\%.}
    \label{fig:ed_workflow}
\end{figure}

For the receiver, researchers defined the objective, the starting tree, and the time budget and provided the tools. They did not demonstrate the task or act during the runs. The receiver designs were compared in the digital twin, with three runs per group (Fig.~\ref{fig:ed_workflow}). The memory was frozen during these runs, and all of them started from the same tree of 1,093 nodes and could use up to 1,893 nodes. The protocol for 6QAM was fixed in advance, whereas the error levels at which we compared the speed, 2.0\% for 6QAM and 9.35\% for 8QAM, were chosen after the runs as the final error of the weakest run with memory, rounded up. 

A larger tree can reach a lower error whatever the design strategy, so designs must be compared with equal resources. Nine preliminary 60-minute runs, with an earlier version of the tools and no limit on the tree, showed this need: two of the three runs without memory grew trees of about 1,100 nodes, whereas most runs with memory ended at about 400, and the runs without memory reached lower errors (2.02--2.40\% against 2.24--2.47\%). We therefore started all runs in the comparison from the same tree of 1,093 nodes and allowed each at most 1,893 nodes.

For the soliton, researchers defined the objective and the time budget of each session, aligned the setup beforehand, approved the use of light sources and heaters, and reviewed part of the microcomb memory. During a session they acted only at the request of the agents, for operations that cannot be performed remotely. This occurred twice in the session of Fig.~\ref{fig:agentic_solitons}(b), to change the reference level of the spectrum analyzer and to realign the fiber, and not at all in the session of Fig.~\ref{fig:agentic_solitons}(f). The agents with and without memory were told only that the resonance lies between 1574 and 1575~nm. Four runs of each group were interleaved within one afternoon, and each run ended when the criteria were met or after 30 minutes. Before a run, the instruments were returned to the same starting point, and the fiber coupling was optimized, by hand when the piezo stage could not recover it. During a run, the agents could realign the input lensed fiber with the piezo stage to maintain the on-chip power. The output coupling drifted during the runs, but this drift does not affect the on-chip power.

The memory from the first chip was extended with five preliminary runs on the second chip, after which the agents evolved the memory. The goal and the instructions were the same for all four runs in Fig.~\ref{fig:transfer_enhancement}(h). Both groups were given the pump wavelength, the general route to the soliton, the advice to move to higher heater currents if attempts failed, and a simulation of this chip. The runs were limited to 60 minutes, and the two with memory were carried out before the two without. The fiber coupling was optimized before each run. In the second run without memory, the heater supply switched off five times during the first 22 minutes.

On this chip, a state counts as a soliton if the powers of 36 comb lines agree with those of a simulated soliton to within 2.5~dB (root mean square), no other simulated state agrees better by more than 0.5~dB, and the intensity noise is low. The pump line is excluded. The colors in Fig.~\ref{fig:transfer_enhancement}(h) give the simulated state closest to each spectrum. In the map in Fig.~\ref{fig:transfer_enhancement}(i), the noise floor of the amplifier was subtracted, the comb lines were widened to be visible, and consecutive spectra were interpolated.

\bibliography{Agentic_photonics}

\end{document}